\documentclass[conference]{IEEEtran}
\IEEEoverridecommandlockouts
\usepackage{cite}
\usepackage{amsmath,amssymb,amsfonts}
\usepackage{algorithmic}
\usepackage{graphicx}
\usepackage{textcomp}
\usepackage{xcolor}
\def\BibTeX{{\rm B\kern-.05em{\sc i\kern-.025em b}\kern-.08em
    T\kern-.1667em\lower.7ex\hbox{E}\kern-.125emX}}
\usepackage[T1]{fontenc}
\usepackage{booktabs}
\usepackage{multirow}
\usepackage{siunitx}
\usepackage{tikz}
\usetikzlibrary{positioning,arrows.meta}
\definecolor{cData}{HTML}{DCE8F5}\definecolor{cDataB}{HTML}{8FB3DA}
\definecolor{cAug}{HTML}{D9EFE5}\definecolor{cAugB}{HTML}{7FC4A6}
\definecolor{cStat}{HTML}{ECE6DA}\definecolor{cStatB}{HTML}{BFB497}
\definecolor{cQubo}{HTML}{E6E0F5}\definecolor{cQuboB}{HTML}{A69BD6}
\definecolor{cSolve}{HTML}{F6D9E4}\definecolor{cSolveB}{HTML}{D58FAD}
\definecolor{cSub}{HTML}{FCE5C5}\definecolor{cSubB}{HTML}{E2B66A}
\definecolor{cModel}{HTML}{F8DAD3}\definecolor{cModelB}{HTML}{DD9682}
\usepackage[hidelinks]{hyperref}
\usepackage{xurl}
\usepackage[capitalise,noabbrev]{cleveref}
\crefname{figure}{Fig.}{Figs.}
\Crefname{figure}{Fig.}{Figs.}
\crefname{table}{Table}{Tables}
\crefname{section}{Section}{Sections}
\crefname{equation}{}{}
\creflabelformat{equation}{(#2#1#3)}

\graphicspath{{figures/}}

\begin{document}

\title{Certified Classical Baselines for Quantum-Inspired QUBO Solvers in
Fixed-Budget Fraud Feature Selection
}

\ifdefined\anonymous
\author{\IEEEauthorblockN{Anonymous Author(s)}
\IEEEauthorblockA{Affiliation withheld for review}}
\else

\author{\IEEEauthorblockN{1\textsuperscript{st} Cheng-Ying Wu}
\IEEEauthorblockA{\textit{Master's Program in Intelligent}\\
\textit{Computing and Big Data}\\
\textit{Chung Yuan Christian University}\\
Taoyuan, Taiwan \\
yingbow0115@gmail.com}
\and
\IEEEauthorblockN{2\textsuperscript{nd} Chi-Mao Lai}
\IEEEauthorblockA{\textit{Master's Program in Intelligent}\\
\textit{Computing and Big Data}\\
\textit{Chung Yuan Christian University}\\
Taoyuan, Taiwan}
\and
\IEEEauthorblockN{3\textsuperscript{rd} Yen-Jui Chang}
\IEEEauthorblockA{\textit{Master's Program in Intelligent}\\
\textit{Computing and Big Data}\\
\textit{and Quantum Information Center}\\
\textit{Chung Yuan Christian University}\\
Taoyuan, Taiwan \\
aceest@cycu.edu.tw (corresponding author)}
}
\fi

\maketitle

\begin{abstract}
Banks can hold thousands of candidate fraud features, but the scoring system admits only a fixed number $K$, since each input must be computed for every transaction; the selection must be fast while maintaining detection performance. Written as a quadratic unconstrained binary optimization (QUBO)
problem with a cardinality penalty, this selection becomes an Ising problem for quantum annealers and for quantum-inspired QUBO solvers, which run Ising heuristics on classical hardware. On IEEE-CIS fraud data grown synthetically to 3{,}000 features and 4.2 million selection rows, we measure a Compal GPU annealer (CGA), a quantum-inspired QUBO solver, against two classical baselines, simulated annealing (SA) and a widely used minimum-redundancy
maximum-relevance (mRMR) package, and certify solution quality with a semidefinite relaxation. With a 1\,s budget, CGA comes within 0.69\% of the certified lower bound in all 36 configurations. With 17--28\% of the features, the median selection of every QUBO configuration keeps
at least 98\% of the full model's test ROC AUC. Tuned SA and CGA beat the mRMR package in test ROC AUC at 24 and 23 of 24 budgets, but not in top-1\% recall on 3{,}000 features. Better solutions did not give better models: tuned SA, 3.5--9\% better in objective than default SA, has the higher four-fold mean
average precision in only 18 of 36 matched configurations, 35 of them within the noise floor. A quantum annealer need not reach the optimum to match them in model quality and could gain on time or energy.
\end{abstract}


\section{Introduction}
\label{sec:intro}

\begin{figure*}[t]
\centering
\begin{tikzpicture}[
  font=\footnotesize,
  box/.style={draw, rounded corners=3pt, align=center, inner sep=2pt, line width=0.6pt},
  arr/.style={-{Stealth[length=2mm]}, semithick, draw=black!65},
  data/.style={box, fill=cData, draw=cDataB},
  aug/.style={box, fill=cAug, draw=cAugB},
  stat/.style={box, fill=cStat, draw=cStatB},
  qubo/.style={box, fill=cQubo, draw=cQuboB},
  solv/.style={box, fill=cSolve, draw=cSolveB},
  sub/.style={box, fill=cSub, draw=cSubB},
  model/.style={box, fill=cModel, draw=cModelB}]
  \node[data, text width=2.9cm, minimum height=1.2cm] (raw) at (1.55,0)
    {\textbf{IEEE-CIS}\\590{,}540 transactions\\431 features};
  \node[data, text width=3.0cm, minimum height=1.2cm] (split) at (5.5,0)
    {\textbf{Chronological split}\\70/10/20 by time\\encoders fit on train};
  \node[aug, text width=3.3cm, minimum height=0.55cm] (feat) at (9.65,0.33)
    {\textbf{Feature expansion} D2, D4: 3{,}000};
  \node[aug, text width=3.3cm, minimum height=0.55cm] (rows) at (9.65,-0.33)
    {\textbf{Sample augmentation} D3, D4: 4.2M};
  \node[stat, text width=3.1cm, minimum height=1.2cm] (stats) at (14.0,0)
    {\textbf{One streaming pass}\\$\sum X$, $X^\top X$, $X^\top y$\\$\rightarrow r_i,\ d_{ij}$};
  \node[qubo, text width=3.1cm, minimum height=1.2cm] (qubo) at (14.0,-1.95)
    {\textbf{QUBO} $Q(\alpha,\gamma^*,K)$\\relevance vs.\ redundancy\\+ budget penalty};
  \node[solv, text width=2.6cm, minimum height=0.55cm] (sa) at (10.15,-1.62)
    {\textbf{SA} (CPU) default, tuned};
  \node[solv, text width=2.6cm, minimum height=0.55cm] (cga) at (10.15,-2.28)
    {\textbf{CGA} (GPU) 1\,s budget};
  \node[sub, text width=1.9cm, minimum height=1.2cm] (subset) at (7.1,-1.95)
    {\textbf{$K$ features}\\120 or 500};
  \node[model, text width=2.7cm, minimum height=1.2cm] (xgb) at (4.25,-1.95)
    {\textbf{XGBoost}\\original train rows\\$\alpha$ by 4-fold AP};
  \node[model, text width=2.0cm, minimum height=1.2cm] (test) at (1.2,-1.95)
    {\textbf{Test once}\\AUC, AP,\\top-1\% recall};
  \node[box, dashed, text width=4.6cm, minimum height=0.4cm, inner sep=1.5pt] (mrmr) at (6.0,-0.98)
    {\textbf{Baseline} \texttt{mrmr\_selection} (greedy)};
  \draw[arr] (raw) -- (split);
  \draw[arr] (split.east) -- ++(0.3,0) |- (feat.west);
  \draw[arr] (split.east) -- ++(0.3,0) |- (rows.west);
  \draw[arr] (feat.east) -- ++(0.3,0) |- (stats.west);
  \draw[arr] (rows.east) -- ++(0.3,0) |- (stats.west);
  \draw[arr] (stats) -- (qubo);
  \draw[arr] (qubo.west) -- ++(-0.25,0) |- (sa.east);
  \draw[arr] (qubo.west) -- ++(-0.25,0) |- (cga.east);
  \draw[arr] (sa.west) -- ++(-0.25,0) |- (subset.east);
  \draw[arr] (cga.west) -- ++(-0.25,0) |- (subset.east);
  \draw[arr, dashed] (mrmr.south -| subset.north) -- (subset.north);
  \draw[arr] (subset) -- (xgb);
  \draw[arr] (xgb) -- (test);
\end{tikzpicture}
\caption{Pipeline for one stage. The expansions apply separately (D2, D3) or
together (D4), only to the training split and only for selection: every model
trains on original rows. After the streaming pass nothing depends on the
number of rows.}
\label{fig:pipeline}
\end{figure*}
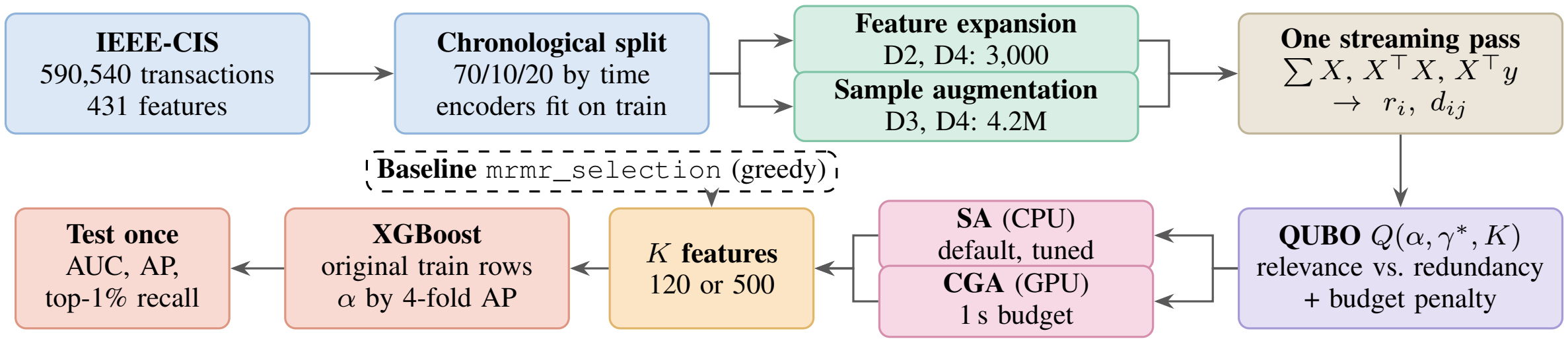

Financial institutions can usually hold thousands of candidate features for fraud detection, but the production model runs on only a limited number. Each feature is validated and often audited one by one and monitored once the model is deployed, and derived features are computed for every transaction the model scores; enriching transactions is costly in production fraud systems~\cite{branco2020interleaved}, the setting of budgeted
prediction~\cite{nan2015budgetrf}. A team therefore fixes a budget $K$ and must choose exactly $K$ features that carry signal about fraud without repeating each other. We take $K$ as given, treat all features equally, and study how to choose the features. The team makes this choice offline and repeats
it at every retraining, so the selection must be fast on thousands of
candidates and millions of rows, and must keep detection performance close to that of the full model. On the real columns of our data, the budget saves audit and derived-feature work more than scoring time: 120 features score a batch only 27\% faster than 431 (\cref{sec:discussion}).

Written as a quadratic unconstrained binary optimization (QUBO)
problem~\cite{lucas2014ising,glover2019qubo}, this goal becomes a single
objective over all $K$-subsets that any QUBO solver can attack, including
quantum annealers~\cite{kadowaki1998quantum} and quantum-inspired QUBO solvers. Such hardware takes no constraints, so the budget must enter as a penalty~\cite{hen2016constrained}. The usual form weights the summed
relevance of the selected features by $\alpha$ and their summed pairwise
redundancy by $1-\alpha$~\cite{milne2018credit,mucke2023fsqc}; we add a budget penalty. Whether such solvers are of practical use here depends on two
things rarely measured together: how close they come to the optimum on
a large table, and whether their selections are better or cheaper than what a
practitioner would otherwise use.

We measure both on a public fraud dataset with up to 3{,}000 features
and 4.2 million rows for selection (90\% of them synthetic). We compare
three routes to a $K$-feature selection on identical data and budgets: the
widely used \texttt{mrmr\_selection} package, which applies the quotient
criterion of minimum-redundancy maximum-relevance (mRMR)~\cite{peng2005mrmr} greedily; simulated annealing (SA), in its default configuration and with a tuned temperature schedule; and a Compal GPU annealer (CGA), a commercial quantum-inspired QUBO solver (\cref{sec:related}). Neither solver is
quantum, and we claim no quantum advantage; instead, the results set the bar a quantum annealer must clear on this problem, and \cref{sec:discussion} works out what the QUBO would demand of one.
Our contributions:
\begin{enumerate}
  \item A pipeline that scales because its statistics come from one
  streaming pass (\cref{fig:pipeline}), with a leakage audit and a budget penalty with an
  explicit sufficient bound and a calibrated minimum
  (\cref{sec:formulation,sec:pipeline}).
  \item Solver quality with certificates (\cref{sec:solver}): CGA with a 1\,s
  budget comes within 0.69\% of a certified lower bound in all 36
  configurations; default SA stays 3.5--9\% above the best known objective
  because its final temperature is too hot: ten times as many sweeps still
  leave it 3.7--6.8\% above.
  \item A comparison of the three routes across budgets
  (\cref{sec:downstream,sec:budgets}): tuned SA and CGA beat the package in test
  ROC AUC (area under the ROC curve) at 24 and 23 of its 24 budgets, by 0.028 and 0.027 on average, but not in
  top-1\% recall at the main budget on 3{,}000 features; per solve, CGA's time is flat in $K$
  and tuned SA's grows threefold, while the package as distributed grows
  linearly. A better objective than default SA's brings no measurable gain
  in the model (\cref{sec:disconnect}).
  \item Four measurement choices that each changed a conclusion
  (\cref{sec:lessons}), and what this QUBO would demand of a quantum annealer: a graph beyond current embeddings and a penalty that squeezes the objective into a few percent of each coupling (\cref{sec:discussion}).
\end{enumerate}

We do not claim that selection improves
accuracy: the all-features model beats the median selection of every method
on every stage; selection buys fewer inputs (17--28\%) while keeping, in median, at least 98\% of its test AUC, but
up to 14\% less fraud in the top 1\% on 3{,}000 features.

\section{Related work}
\label{sec:related}

\paragraph*{Relevance--redundancy criteria}
Battiti's MIFS~\cite{battiti1994mifs} adds features greedily by relevance minus $\lambda$ times the summed redundancy with the features already chosen. Peng et al.'s mRMR~\cite{peng2005mrmr} replaces the sum by the average over the selected set, in a difference form (MID, mutual information difference) and a quotient form. Brown et al.~\cite{brown2012clm} derive these and other criteria from one conditional-likelihood objective and observe that without the average, the redundancy term outgrows the relevance term as the set grows. Global optimization of such criteria has been proposed~\cite{nguyen2014global}, including a semidefinite relaxation search~\cite{naghibi2015sdp}; we use a relaxation only to certify solvers, not to search.

\paragraph*{QUBO formulations of feature selection}
Lucas~\cite{lucas2014ising} and Glover et al.~\cite{glover2019qubo} survey QUBO and Ising formulations of combinatorial problems, including cardinality
constraints enforced by quadratic penalties. Milne et al.~\cite{milne2018credit}
write correlation-based feature selection for credit scoring as $-\alpha$ times the summed relevance plus $(1-\alpha)$ times the summed pairwise correlation, for a quantum annealer. Mücke et al.~\cite{mucke2023fsqc} use the same weighting with mutual information, show that for every $K$ some $\alpha$ makes the minimizer select exactly $K$ features, and find that $\alpha$ by bisection instead of adding a penalty. Ferrari Dacrema et al.~\cite{ferraridacrema2022qafs} enforce the budget with a $(\sum_i x_i-K)^2$ penalty, as we do, and compare quantum-annealing hardware with classical solvers on 15 datasets, reporting
comparable effectiveness. Like these, our objective sums the redundancy; at
fixed $K$, averaging only rescales $\alpha$: with Peng et al.'s $1/K^2$
average, MID is the QUBO with $\alpha=K/(K+2)$ in raw units (0.90 at $K=120$
and 0.98 at $K=500$ after our scaling), so our grid weights redundancy at least as much as MID. Unlike the \texttt{mrmr\_selection} package we compare against, which applies a quotient form ($F$ over mean $|\rho|$) greedily, we optimize globally with $\alpha$ free.

\paragraph*{Ising machines and their evaluation}
Special-purpose solvers for QUBO and Ising problems include quantum
annealers~\cite{kadowaki1998quantum}, simulated bifurcation
machines~\cite{goto2019sb}, digital annealers~\cite{aramon2019da} and GPU
bulk-search solvers~\cite{nakano2023dabs}. Following Jiang et
al.~\cite{jiang2024annealers}, who benchmark quantum, digital and GPU annealers on standard combinatorial problems, we call those that run on classical hardware quantum-inspired QUBO solvers. Rønnow et al.~\cite{ronnow2014speedup} show that speedup claims are easily masked or faked by the choice of classical comparison. On a quantum annealer, a dense QUBO must first be minor-embedded~\cite{choi2008minor,boothby2020pegasus}, and penalty terms take up the dynamic range of the couplings; drivers that commute with the constraint~\cite{hen2016constrained} and Hamming-weight-preserving XY mixers~\cite{hadfield2019qaoa} avoid them. Beyond these studies, we judge solvers by a downstream model rather than the objective alone, certify solution quality at 3{,}000 variables, include a tuned and a default SA, and quantify the cost of the penalty form on quantum hardware.
\section{Problem formulation}
\label{sec:formulation}

Given $n$ candidate features, choose exactly $K$ that are relevant to the label
and not redundant with each other. With $x_i\in\{0,1\}$ indicating that
feature $i$ is selected, we use the generic QUBO form of this trade-off,
\begin{equation}
  E(x) = -\alpha\sum_i r_i x_i + (1-\alpha)\sum_{i<j} d_{ij}x_i x_j
         + \gamma\Big(\sum_i x_i - K\Big)^2 ,
  \label{eq:energy}
\end{equation}
where $r_i$ is the absolute Pearson (point-biserial) correlation of feature $i$
with the binary label, $d_{ij}$
the absolute correlation between features $i$ and $j$, $\alpha\in[0,1]$ the
trade-off, and $\gamma$ the weight of the budget penalty. The first two terms
are the objective of Milne et al.~\cite{milne2018credit} (\cref{sec:related}). Both $r$ and $d$ are
min--max scaled to $[0,1]$ before use, the range of $d$ being taken over its
upper triangle so that the unit diagonal does not set it; because the scaling
is per stage, values of $\alpha$ are comparable within a stage, not across
stages. Because $x_i^2=x_i$,
\eqref{eq:energy} is an upper-triangular QUBO,
\begin{equation}
\begin{gathered}
  Q_{ii} = -\alpha r_i + \gamma(1-2K),\\
  Q_{ij} = (1-\alpha)d_{ij} + 2\gamma\quad (i<j),
\end{gathered}
\end{equation}
plus the constant $\gamma K^2$, which does not affect the minimizer but must be
added back whenever energies are compared or expressed as relative gaps.
With $x_i=(1+s_i)/2$, $s_i\in\{-1,1\}$, it becomes the Ising Hamiltonian
$\sum_i h_i s_i+\sum_{i<j}J_{ij}s_is_j$ that a quantum annealer takes as
input, with $J_{ij}=Q_{ij}/4$ and $h_i=Q_{ii}/2+\tfrac14\sum_{j\neq i}Q_{ij}$
($Q_{ij}=Q_{ji}$); the penalty alone contributes $\gamma/2$ to every coupling
and $\gamma(n-2K)/2$ to every field (\cref{sec:discussion}).

\paragraph*{A finite penalty is exact}
Let $f(S)=-\alpha R(S)+(1-\alpha)D(S)$ be the objective without the penalty. If
$|S|>K$, removing any $i\in S$ changes $f$ by at most $\alpha$ and lowers the
penalty by at least $\gamma$. If $|S|<K$, adding any $j\notin S$ changes $f$ by
at most $(1-\alpha)(K-1)$ and again lowers the penalty by at least $\gamma$.
So every minimizer has exactly $K$ features once
\begin{equation}
  \gamma > \max\{\alpha,\,(1-\alpha)(K-1)\},
  \label{eq:gammabound}
\end{equation}
and $\gamma\to\infty$ is not needed. The bound is loose: for
\eqref{eq:energy} the smallest $\gamma$ that works in practice, $\gamma^*$, is
12 to 22 times smaller in our data. An unnecessarily large $\gamma$ also
costs precision on solvers with fixed-point input
(\cref{sec:protocol}; Mücke et al.~\cite{mucke2023fsqc} make the same point). We therefore
find $\gamma^*$ by a logarithmic coarse sweep followed by bisection, and accept
a $\gamma$ only if \emph{both} solvers return a $K$-feature sample at it,
as the smallest feasible $\gamma$ differs between them (below). The bisection stops
at a 2\% bracket, so $\gamma^*$ has no margin.

The calibrated $\gamma^*$ depends on the solver \emph{and its budget}, not
only on $Q$: on D2 at $\alpha=0.5$, CGA with a 10\,s or 30\,s budget returned, in all six
runs, a 499-feature subset of lower energy than the 500-feature subsets of its
1\,s runs and of two of its three 3\,s runs (\cref{fig:timequality}); and SA with a colder
schedule (\cref{sec:protocol}) returned $K-1$ features at the $\gamma^*$
calibrated for its default schedule at 5 of the 32 budgets of
\cref{sec:budgets}. A better solver finds more of the $(K-1)$-feature states that a
finite penalty leaves below the $K$-feature ones, so $\gamma^*$ must be
calibrated for the solver configuration actually used; even at $\gamma^*$ the
lowest-energy sample has $K-1$ features in 16 of 36 pairs for tuned SA and
10--11 for 1\,s CGA (five runs; at most 0.016\% lower), so we keep the
lowest-energy sample with exactly $K$ features, else the lowest-energy one.

We calibrate $\gamma^*$ for every $(\alpha,\text{stage})$ pair (0.80 to 22),
jointly for tuned SA and 1\,s CGA, and for default SA and 3\,s CGA in an earlier
run; each SA configuration is solved at the $\gamma^*$ calibrated with it (the
two agree in 24 of 36 pairs).
\section{Data and scalable pipeline}
\label{sec:pipeline}

\subsection{Data and the four stages}
\label{sec:data}

We use the IEEE-CIS Fraud Detection data~\cite{ieeecis2019}: 590{,}540
transactions joined to their identity records, 431 features, and a fraud rate
of 3.5\%. Of the 31 categorical columns, those with at most 32 categories are
integer-coded and the rest frequency-encoded, with missing as a category and
encoders fit on the training split only. The other missing cells (40.93\% of
the table) keep the sentinel $-999$, also when $r$ and $d$ are computed, so
that shared missingness counts as dependence. The split is chronological,
70/10/20 by transaction time: 413{,}378 / 59{,}053 / 118{,}109 rows with
fraud rates of 3.517 / 3.490 / 3.441\%.

Four stages cross two feature counts with two training sizes:
\begin{itemize}
  \item \textbf{D1}: the original data, 431 features, $K=120$.
  \item \textbf{D2}: 3{,}000 features, $K=500$. The extra 2{,}569 are
  products of randomly paired base features (seed 42), a synthetic device to
  raise the dimension, not features a fraud team would engineer. 175 of the
  3{,}000 (54 in D4) are exact copies of another, 42 in each because a pair
  was drawn twice; we keep them.
  \item \textbf{D3}: D1 with the training split grown to 4.2 million rows at
  the original fraud rate: fraud rows by SMOTE~\cite{chawla2002smote}
  ($k=5$), non-fraud rows by resampling, and Gaussian noise of 0.05 column
  standard deviations on the 399 numeric columns of every added row
  (categorical and sentinel cells untouched); 90\% of its training rows are
  synthetic.
  \item \textbf{D4}: D2 augmented as D3.
\end{itemize}
Validation and test splits are never augmented (\cref{fig:pipeline}). D3 and
D4 are not additional real data: they test the pipeline at 4.2 million rows,
where a dense in-memory approach fails on D4, and their downstream results are
a stress test.

\paragraph*{Streaming moments}
The objective needs only $r$ and $d$, which follow from $\sum X$, $X^\top X$
and $X^\top y$ accumulated in float64 over blocks of 100{,}000 rows in one
pass, so memory grows with features, not rows. On D4 (4.2M $\times$ 3{,}000)
the pass takes 127\,s.

\paragraph*{Leakage audit}
Four automated checks pass on all stages: the encoders depend on the training
split only, the correlations and the 2{,}569 interaction pairs are reproduced
from it, and 40 sampled interaction columns are exact products of their
parents.

\subsection{Feasibility}

\Cref{tab:feasibility} compares the time to select $K$ features with the widely
used \texttt{mrmr\_selection} package (0.2.8, defaults: $F$-statistic
relevance, Pearson redundancy, relevance over mean redundancy), which reads
the same encoded training split as a dense table and computes its own
statistics; for fairness, the QUBO side includes the statistics pass. On D4 the
package's loader exceeds our 64\,GB limit (the float32 matrix alone is
46.9\,GB). Its statistics, however, follow from ours ($F=(n-2)r^2/(1-r^2)$
and $|\rho|$), and its greedy steps on them reproduce its selections exactly
on D1--D3, take under 0.1\,s and complete D4, where we report them. Greedy
search never revisits a choice, so it need not optimize even its own
criterion: under the package's set-level quotient (mean $F$ over mean
$|\rho|$), the QUBO selections score 1.1--1.9 times higher on every stage.
Calibrating $\gamma^*$, excluded from \cref{tab:feasibility}, takes 15--26
solves per $\alpha$, up to 2{,}759\,s at 3{,}000 features, almost all of it
SA; \cref{sec:budgets} shows how each route's time grows with $K$.

\begin{table}[t]
  \centering
  \caption{Time to select $K$ features, in seconds. Indented rows are
  alternatives after the shared statistics pass: build $Q$, convert it and
    solve once at $\gamma^*$ (median over the nine $\alpha$, no calibration).}
  \label{tab:feasibility}
  \small
  \setlength{\tabcolsep}{4.5pt}
  \begin{tabular}{@{}lrrrr@{}}
    \toprule
    & \multicolumn{2}{c}{431 features} & \multicolumn{2}{c}{3{,}000 features} \\
    \cmidrule(lr){2-3}\cmidrule(l){4-5}
    & D1 & D3 & D2 & D4 \\
    \midrule
    \texttt{mrmr\_selection} as distributed & 92 & 864 & 2{,}527 & OOM \\
    \midrule
    Statistics pass & 1.4 & 15.1 & 12.7 & 127 \\
    \quad + \texttt{mrmr}, streamed & 0.002 & 0.002 & 0.09 & 0.09 \\
    \quad + CGA (1\,s) & 1.3 & 1.3 & 3.0 & 3.0 \\
    \quad + SA default & 2.0 & 2.0 & 142 & 143 \\
    \quad + SA tuned & 1.4 & 1.4 & 104 & 104 \\
    \bottomrule
  \end{tabular}
\end{table}
\section{Experimental protocol}
\label{sec:protocol}

\paragraph*{Solvers}
Both QUBO solvers receive the same $Q$. \emph{SA} is D-Wave's
\texttt{neal}~\cite{kirkpatrick1983sa,dwaveneal}: 50 seeded reads of 1{,}000
sweeps on a geometric schedule. \emph{SA default} lets \texttt{neal} derive its
temperature range from $Q$; as it takes the final temperature from the
smallest coefficients, and the penalty keeps every off-diagonal coefficient at
$2\gamma$ or more, that temperature is hot compared with the differences in $f$
between $K$-subsets (\cref{sec:solver}). \emph{SA tuned} multiplies the final
inverse temperature by 100. \emph{CGA}, the Compal GPU Annealer, is a
commercial quantum-inspired QUBO solver (\cref{sec:related}) that its vendor
describes as massively parallel simulated annealing on NVIDIA
GPUs~\cite{compal2025cgaqx}; we use its Python SDK (compal\_solver 0.0.1) with
a 1\,s budget and no seed. By that description the two solvers differ in
schedule, implementation and hardware rather than in algorithm. Each
configuration is solved at its calibrated $\gamma^*$ (\cref{sec:formulation}),
once in the $\alpha$ and $K$ sweeps and ten times (seeds or runs) at the chosen
$\alpha$.

\paragraph*{Recomputed energies}
Every reported energy is recomputed in float64 from the returned subset, and
relative gaps include the constant $\gamma K^2$. CGA reads $Q$ scaled by
$10^4$ and rounded to integers, and in every run we checked it reported the
energy of that integer matrix with each odd off-diagonal coefficient reduced
by one unit (integer halving): 0.35 too low at $K=120$ and 6.2--6.3 at
$K=500$. The rounding itself changes a coefficient by at most
$1.5\times10^{-4}$, against up to $(1-\alpha)\cdot10^4$ integer levels for
redundancy, so the input precision is adequate; the SDK never signalled
overflow.

\paragraph*{Optimality certificates}
For a feasible subset the energy equals $f(S)$. We compare each solver's $f$
with the best value found by any run, improved by single-exchange tabu search,
and bound the optimum from below by the doubly nonnegative semidefinite
relaxation~\cite{luo2010sdr} of $\min f$ over $K$-subsets
($\mathrm{diag}(X)=x$, $\sum_i x_i=K$, $X\mathbf{1}=Kx$, $X\ge0$). The bound
holds for any dual point: the dual objective, with the multipliers of $X\ge0$
clipped at zero, minus $(1+K)$ times the most negative eigenvalue of the dual
slack matrix, since the moment matrix has trace $1+K$. We can therefore stop
SCS~\cite{odonoghue2016scs} early, after 1{,}000 iterations on 3{,}000
variables (4.5--5.8\,h each).

\paragraph*{Timing}
Times cover building $Q$ (0.15\,s at 3{,}000 variables), converting it to each
solver's input and solving: a binary quadratic model for SA (plus, for tuned
SA, the short run that returns \texttt{neal}'s derived temperatures) and a
text file for CGA (65.5--69.8\,MiB at 3{,}000 variables, about 1\,s to write).
All timings come from one machine, to which the CGA licence is bound (Intel
Core Ultra 7 265K, 62\,GB RAM, NVIDIA GeForce RTX 5070 Ti, Linux 7.0), with no
other load; SA runs single-threaded unless stated. They time tools as
deployed, a GPU solver against a CPU library, not
algorithms~\cite{ronnow2014speedup}.

\paragraph*{Model and choice of $\alpha$}
The downstream model is XGBoost~\cite{chen2016xgboost} 3.4.1 (100 rounds,
depth 6, learning rate 0.3, no subsampling or class weights, seed 42). For each
stage and solver configuration, $\alpha\in\{0.1,\dots,0.9\}$ is chosen by
average precision (AP), which weighs the top of the ranking where alerts are
raised~\cite{dalpozzolo2018fraud}, averaged over four expanding time-ordered
folds: three within the training split, each validated on the next 59{,}053
rows, and the validation split itself (ties go to the smaller $\alpha$). The
chosen selection is evaluated once on test by ROC AUC, AP and top-1\% recall.
On D3 and D4 the features come from the augmented statistics, but models train
on the original rows of D1 and D2 and share their validation and test rows.

\paragraph*{Noise floor}
We replace 1\% or 2\% of the CGA selection by random unselected features
(10 draws each) and record the change in four-fold mean AP and in test
metrics. Mean AP moves with a standard deviation of 0.004--0.017 and by up to
0.008--0.045 per stage, while the best two values of $\alpha$ differ by at most
0.008, so the chosen $\alpha$ is partly chance. For test differences we take
one selection per configuration (SA seed 42; CGA's most frequent) and compute
paired bootstrap 95\% percentile intervals over 2{,}000 resamples of the
118{,}109 test rows; the XGBoost seed has no effect.

\paragraph*{Baselines}
All features, and \texttt{mrmr\_selection} with default settings and the same
$K$ (\cref{sec:pipeline}).
\section{Results}
\label{sec:results}

\subsection{Solver level}
\label{sec:solver}

\paragraph*{Objective}
Over the 36 configurations of the $\alpha$ sweep (nine values on each of four
stages, $K=120$ or $500$), the best objective found lies within 0.69\% of the
certified lower bound in all 36 and within 0.08\% in 29; the seven exceptions
are the largest values of $\alpha$ (0.9 on every stage, 0.7--0.8 on D2 and 0.8
on D4), where the relaxation is weaker. CGA with a 1\,s budget returns exactly
$K$ features in all 36 and comes within 0.0011\% of the best objective in every
one, so its distance from the true optimum is at most 0.69\%.

\begin{figure*}[t]
  \centering
  \includegraphics[width=\textwidth]{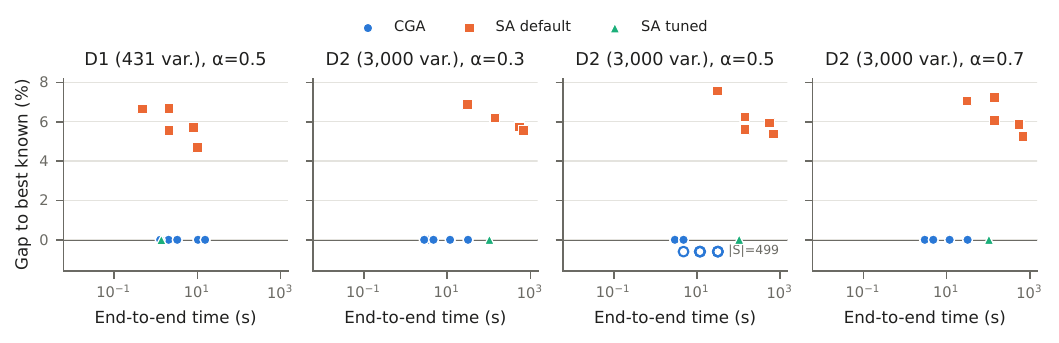}
  \caption{Gap in $f$ (float64) to the best known feasible solution against
  end-to-end time ($Q$ built and converted). CGA: 1, 3, 10, 30\,s, three runs
  each. SA default: (reads, sweeps) $\in$ \{(50,1k), (10,1k), (10,5k), (10,20k),
  (50,5k)\}; SA tuned: (50,1k), final inverse temperature $\times100$. Times below 0.01\,s drawn at 0.01\,s; open
  markers: $K-1$ features.}
  \label{fig:timequality}
\end{figure*}

SA with its default schedule also returns $K$ features in all 36 but stays
3.5--9.0\% above the best objective; ten times as many sweeps leave it
3.7--6.8\% above (six configurations). A colder end closes the gap: with the final inverse temperature multiplied by 10 the gap falls to
0.001--0.09\%, and with the factor of 100 used for tuned SA it is at most
0.026\% over all 36 configurations (re-calibrated, \cref{sec:formulation};
\cref{fig:timequality} shows four of them at several budgets).

\paragraph*{Time}
Including building and converting $Q$, CGA takes 1.3\,s at 431 variables and
3.0\,s at 3{,}000 against its 1\,s budget. SA
default takes 2.0\,s and 142\,s, SA tuned 1.4\,s and 104\,s with 50 reads of
1{,}000 sweeps on one thread (medians over the nine values of $\alpha$), 35
times CGA's time on 3{,}000 variables for about the same objective. Fewer
reads do not shorten this: one read returns $K$ features at $\gamma^*$ in only
61\% of runs on 3{,}000 variables, and where it fails, a 6.25\% larger $\gamma$
that restores $K$ leaves it 0.27--0.78\% above the best objective. Split over
25 processes on the 20-core CPU (fastest of 10, 20 and 25), it takes 27\,s, 9 times CGA's. On 431 variables it takes 0.23\,s, less than CGA at any budget (0.47\,s at 0.2\,s).

\paragraph*{Consistency}
All 120 repeated runs at the chosen $\alpha$ returned exactly $K$ features.
CGA's ten unseeded runs gave one subset on D1 and D3, on D2 subsets that
differ only in identical columns, and on D4 eight subsets within 0.00003\% in $f$; tuned SA's
ten seeds gave ten subsets on every stage, within 0.016\% of each other in $f$.

\subsection{Downstream at the main budget}
\label{sec:downstream}

\Cref{tab:downstream} reports test-set ROC AUC, average precision and
top-1\% recall with $\alpha$ chosen by four-fold mean AP and reported once on
test. The three solver configurations, whose objectives differ by up to 9\%,
lie within 0.008 of each other in median AUC on every stage, in no consistent
order. In average precision the leader changes with the stage.

\begin{table}[t]
  \centering
  \caption{Test-set results at the $\alpha$ chosen by four-fold mean AP:
  median and [min, max] over 10 seeds (SA) or runs (CGA). D3 and D4 train on
  the original rows. $^\ddagger$Package criterion on the streamed statistics
  (\cref{sec:pipeline}).}
  \label{tab:downstream}
  \footnotesize
  \setlength{\tabcolsep}{2pt}
  \begin{tabular}{@{}lcccc@{}}
    \toprule
    & \multicolumn{2}{c}{431 features} & \multicolumn{2}{c}{3{,}000 features} \\
    \cmidrule(lr){2-3}\cmidrule(l){4-5}
    \emph{ROC AUC} & D1 & D3 & D2 & D4 \\
    \midrule
    All features      & \multicolumn{2}{c}{0.8861} & \multicolumn{2}{c}{0.8803} \\
    \texttt{mrmr\_selection} & 0.8408 & 0.8301 & 0.8440 & 0.8431$^\ddagger$ \\
    SA default        & 0.8757 & 0.8743 & 0.8706 & 0.8712 \\
                      & {\scriptsize[.8623,\,.8815]} & {\scriptsize[.8618,\,.8815]}
                      & {\scriptsize[.8619,\,.8760]} & {\scriptsize[.8644,\,.8763]} \\
    SA tuned          & 0.8798 & 0.8780 & 0.8674 & 0.8724 \\
                      & {\scriptsize[.8738,\,.8824]} & {\scriptsize[.8739,\,.8810]}
                      & {\scriptsize[.8620,\,.8711]} & {\scriptsize[.8667,\,.8752]} \\
    CGA (1\,s)        & 0.8817 & 0.8696 & 0.8662 & 0.8756 \\
                      & {\scriptsize[.8817,\,.8817]} & {\scriptsize[.8696,\,.8696]}
                      & {\scriptsize[.8662,\,.8662]} & {\scriptsize[.8747,\,.8764]} \\
    \midrule
    \multicolumn{5}{@{}l}{\emph{Average precision}} \\
    All features      & \multicolumn{2}{c}{0.481} & \multicolumn{2}{c}{0.471} \\
    \texttt{mrmr\_selection} & 0.390 & 0.385 & 0.417 & 0.426$^\ddagger$ \\
    SA default        & 0.458 & 0.455 & 0.431 & 0.426 \\
                      & {\scriptsize[.381,\,.474]} & {\scriptsize[.400,\,.470]}
                      & {\scriptsize[.400,\,.441]} & {\scriptsize[.389,\,.439]} \\
    SA tuned          & 0.465 & 0.469 & 0.415 & 0.427 \\
                      & {\scriptsize[.459,\,.480]} & {\scriptsize[.455,\,.476]}
                      & {\scriptsize[.373,\,.431]} & {\scriptsize[.406,\,.439]} \\
    CGA (1\,s)        & 0.474 & 0.447 & 0.406 & 0.431 \\
                      & {\scriptsize[.474,\,.474]} & {\scriptsize[.447,\,.447]}
                      & {\scriptsize[.406,\,.406]} & {\scriptsize[.430,\,.431]} \\
    \midrule
    \multicolumn{5}{@{}l}{\emph{Top-1\% recall}} \\
    All features      & \multicolumn{2}{c}{0.238} & \multicolumn{2}{c}{0.244} \\
    \texttt{mrmr\_selection} & 0.226 & 0.224 & 0.237 & 0.242$^\ddagger$ \\
    SA default        & 0.237 & 0.234 & 0.231 & 0.225 \\
                      & {\scriptsize[.201,\,.247]} & {\scriptsize[.207,\,.248]}
                      & {\scriptsize[.218,\,.238]} & {\scriptsize[.204,\,.234]} \\
    SA tuned          & 0.240 & 0.238 & 0.212 & 0.217 \\
                      & {\scriptsize[.236,\,.244]} & {\scriptsize[.232,\,.243]}
                      & {\scriptsize[.188,\,.226]} & {\scriptsize[.210,\,.221]} \\
    CGA (1\,s)        & 0.241 & 0.236 & 0.208 & 0.213 \\
                      & {\scriptsize[.241,\,.241]} & {\scriptsize[.236,\,.236]}
                      & {\scriptsize[.208,\,.208]} & {\scriptsize[.212,\,.213]} \\
    \bottomrule
  \end{tabular}
\end{table}

Three caveats apply. First, the full model beats the
median selection of every method on every stage, by 0.004 to 0.010 over the
best one; for the representative selections, 10 of the 12 paired
intervals exclude zero. Fixed-budget
selection buys a model with $K$ inputs instead of 431 or
3{,}000. Second, every QUBO configuration beats
the \texttt{mrmr\_selection} package by 0.02 to 0.05 AUC on every stage, on D4
through its streamed version (paired intervals $+0.016$ to $+0.057$, all
excluding zero); as the package differs in statistic, criterion, and search,
we attribute the gap to the route as a whole. Third, the advantage holds in ranking
metrics such as ROC AUC and the Kolmogorov--Smirnov (KS) statistic, but not at the top of the ranking.
On D2 the package has the highest top-1\% recall of all selections, 0.237
against 0.208--0.231: above tuned SA and CGA by $+0.027$ and $+0.029$ (paired
intervals excluding zero), level with default SA ($-0.001$). On D4 its
recall is above all three ($+0.013$ to $+0.029$). On D2, swapping 2\% of
CGA's selection for random features raised its recall in all ten draws,
by up to 0.021, so the shortfall there lies in this selection rather than in the route.

\subsection{Across budgets}
\label{sec:budgets}

To compare the three routes at other budgets, we fix $\alpha$ per stage at 1\,s CGA's choice in the main
experiment (0.4; 0.6 on D4) and vary $K$ from 30 to 360 at 431 features and
from 50 to 1{,}500 at 3{,}000. We calibrate $\gamma^*$ per $K$ for default SA
and 3\,s CGA and raise it by 6.25--12.5\% at the 5 budgets ($K\le200$) where
tuned SA returns $K-1$ features. The
package's time at $K$ is that of its first $K$ greedy steps, data loading
included.

\begin{figure*}[t]
  \centering
  \includegraphics[width=\textwidth]{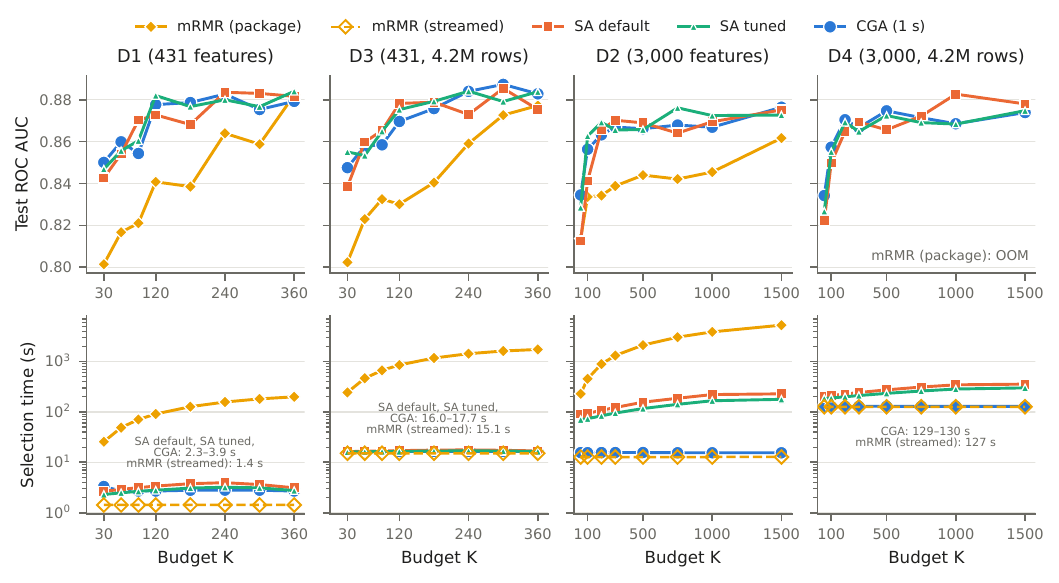}
  \caption{Test ROC AUC (top) and selection time (bottom, log scale) against
  the budget $K$; $\alpha$ fixed per stage (0.4; D4 0.6), one run per point.
  QUBO times include the statistics pass, building and converting $Q$, and the solve, not calibrating
  $\gamma$. \texttt{mrmr\_selection} exceeds the memory limit on D4
  (\cref{sec:pipeline}). Dashed: its greedy steps on our streamed statistics
  (time only); coinciding lines are labeled with their values.}
  \label{fig:kthree}
\end{figure*}

\Cref{fig:kthree} shows the result. Tuned SA and CGA beat the package in test AUC at 24 and 23 of its 24 budgets (it has none on D4), by 0.028 and 0.027 on average and by up to 0.05 at the smallest $K$; the exception is $K=360$ on D1, where CGA trails by 0.003; default SA beats it at 21. Among the solvers there is no consistent
order: tuned SA and CGA beat default SA at 18 and 16 of 32 budgets, and CGA
beats tuned SA at 17, by $-0.008$ to $+0.008$, although its objective is
lower at 31 of 32.

The routes differ most in time. The package as distributed recomputes
correlations from the rows at every step, so its time grows linearly with $K$, up to 200\,s on D1, 1{,}740\,s on D3 and 5{,}280\,s on D2. After the
statistics pass, paid once for all budgets, CGA needs 1.3\,s at 431 features
and about 3\,s at 3{,}000 for any $K$, tuned SA 0.9--1.8\,s and 58--174\,s
(threefold from $K=50$ to 1{,}500), and the package's greedy steps on the same statistics under 0.12\,s, the fastest of all.

\subsection{Solution quality and model quality}
\label{sec:disconnect}

Default and tuned SA solve the same problem at the same $\alpha$ to objectives 3.5--9\% apart, which isolates the effect of solution quality from that of the
solver. Paired by stage and $\alpha$ (36 pairs, seed 42), tuned SA has the
higher four-fold mean AP, the criterion that chooses $\alpha$, in 18 of 36; the
differences range from $-0.015$ to $+0.042$ with mean $+0.002$, and 35 of 36
lie within the largest change that swapping 1--2\% of a selection produces
on that stage (\cref{sec:protocol}). CGA, the best of the three on the
objective, has a higher mean AP than tuned SA in 15 pairs and ties in 3,
and than default SA in 18 of 36 (validation AUC: tuned SA higher in 21). Tuned
SA's median test AUC differs from default SA's by $-0.003$ to $+0.004$
(\cref{tab:downstream}). The two selections share 85\% of their features (Jaccard index 0.74), but 60\% of the swapped ones have a counterpart with $|\rho|\ge0.9$ in the other (87\% at 0.7), so they differ mainly by swaps among correlated features. Moving from default SA's solutions to near-optimal ones brought no measurable gain.

\section{Lessons for evaluating QUBO solvers}
\label{sec:lessons}

Four measurement choices changed a conclusion when first made the convenient
way; each applies to any QUBO solver, quantum annealers included.
(i)~\emph{Self-reported energy}: CGA's reported energies are those of an
integer-rounded, halved matrix and are low by up to 6.3 at $K=500$; recompute every energy from the returned
subset, in float64, with the constant offset. (ii)~\emph{An untuned baseline}: default SA trailed CGA by 3.5--9\% until its final temperature was lowered; ten times as many sweeps did not help. Check an annealing baseline's final temperature against the scale of the objective, not of $Q$, whose smallest coefficients the penalty
sets (\cref{sec:protocol}). (iii)~\emph{Timing
that omits conversion}: against tuned SA's single-threaded sampler alone
(101\,s), CGA's 1\,s budget would look 100 times faster, not 35 (9 with SA's
reads in parallel).
(iv)~\emph{Downstream noise}: measure the floor from swapping 1--2\% of a selection before ranking
solvers downstream.

\section{Discussion and limitations}
\label{sec:discussion}

\paragraph*{For a fraud team}
The choice of route depends on the metric. For ROC AUC the QUBO route beat the
package at almost every budget (\cref{sec:budgets}), and default SA, several
percent off in objective, did as well, so
between SA and CGA the choice comes down to time and hardware. On the real 431 columns SA with parallel reads is faster.
On 3{,}000 CGA is: across budgets (\cref{fig:kthree}), its route on D4 takes 129\,s, mostly the statistics pass and 3\,s more than the package's criterion
on our statistics, against 186--356\,s for SA. For average precision no
configuration led on every stage. For recall in the top 1\% of scores
the QUBO route has no consistent advantage: on 3{,}000 features the package
caught at least as much fraud as any QUBO selection, at the lowest cost
(\cref{sec:downstream}). At scoring time (measured offline) the budget saves most at 3{,}000 features: a
batch scores three times faster and the product features, which alone take
over ten times as long as scoring, shrink to one seventh. The saving is largest where
selection costs detection: on 3{,}000 features the QUBO selections catch
5--14\% less fraud than the full model in the top 1\% of scores, the
package 1--3\%; on the real 431 columns CGA's loses none
on D1 and 1\% on D3 (\cref{tab:downstream}).

\paragraph*{Implications for quantum annealers}
These solvers, all on classical hardware, set the bar here: within 0.69\% of a certified
bound in 1\,s, and solutions 3.5--9\% apart in objective gave models within
the noise floor, so a quantum solver need not reach the optimum to match
them in model quality and could gain on time or energy. The QUBO shows
what it would face.
(i)~\emph{Size}: 431 or 3{,}000 fully
connected variables exceed the complete graph of 182 variables that a Pegasus
$P_{16}$ processor embeds~\cite{boothby2020pegasus}, so the problem would
need decomposition or a hybrid solver. (ii)~\emph{Precision}: in Ising form
(\cref{sec:formulation}) the penalty adds $\gamma/2$ to every coupling and
$\gamma(n-2K)/2$ to every field ($95.5\gamma$ on D1, $1000\gamma$ on D2),
while redundancy adds at most $(1-\alpha)/4$ to a coupling. As $\gamma^*$ lies
12 to 22 times below $(1-\alpha)(K-1)$, redundancy is at most 8.5\% of a
coupling at $K=120$ and 2.2\% at $K=500$, and 0.42\% and 0.10\% at the
sufficient bound~\eqref{eq:gammabound}. CGA resolves this with $(1-\alpha)\cdot10^4$ integer
levels for redundancy (\cref{sec:protocol}); on analog hardware the penalty takes the
dynamic range the objective needs~\cite{hen2016constrained}, and $\gamma^*$,
which already admits $(K-1)$-feature states (\cref{sec:formulation}), cannot
be lowered to compensate. (iii)~\emph{Barriers}: the penalty adds $\gamma$ to
every $(K\pm1)$-subset that a single-flip path between two $K$-subsets must
cross, consistent with one-read SA degrading sharply when $\gamma$ grows by
6.25\% (\cref{sec:solver}). Drivers that commute with
$\sum_i x_i$~\cite{hen2016constrained} and XY mixers~\cite{hadfield2019qaoa}
keep the search within $K$-subsets and so remove the penalty, its calibration
and its barriers, making fixed-budget selection a natural benchmark for
constrained quantum annealing.

\paragraph*{Limitations}
(1)~One dataset (IEEE-CIS) in four variants, three partly synthetic; the 3{,}000-feature and 4.2M-row stages are a synthetic stress test of selection. (2)~Across budgets, $\alpha$ is fixed per stage, with
one run per budget, and $\gamma$ is raised where needed, not re-minimized. (3)~SA was tuned along one direction (the final
temperature, factors 10 and 100); CGA only in its run time.
(4)~One downstream model (XGBoost, fixed settings); $\alpha$ is chosen by
mean AP over time-ordered folds, three of which the selection statistics and
encoders had already seen, and the best two values lie within the noise floor; no metric weights fraud by amount; no study of drift or of a
selection's stability across retraining. We did not check
selected features for proxies of protected attributes. (5)~CGA is proprietary; its integer input format and
the energy discrepancy we traced are specific to it. (6)~We take $K$ as given;
its scoring cost was measured offline, without fetching a transaction's
history. (7)~With $\gamma$ calibrated (\cref{sec:pipeline}; almost all SA time), the $\alpha$ grid alone makes the QUBO route take longer than the package as distributed on D1 and D2. (8)~The $-999$ sentinel makes relevance and redundancy partly reflect missingness.

\section{Conclusion}
\label{sec:conclusion}

Fixed-budget feature selection written as an $\alpha$/$(1-\alpha)$ QUBO runs at 3{,}000 features and 4.2 million rows because its statistics are streamed; after that one pass it selects in
seconds and keeps, in median, at least 98\% of the full model's test AUC. A quantum-inspired GPU annealer with a 1\,s budget comes within 0.69\% of a certified lower
bound in every configuration, and simulated annealing does too once its final temperature is lowered, at about 9 times CGA's time on 3{,}000 features. Both beat a widely used mRMR package in test AUC at almost every budget, though not in top-1\% recall on 3{,}000 features, so we credit the route as a whole; and solving better than default simulated annealing brought no
measurable gain. A quantum annealer therefore need not reach the optimum to match their models, and could gain on time or energy.

\section*{Acknowledgment}
\ifdefined\anonymous\else
Supported by NSTC, Taiwan (NSTC 114-2112-M-033-010-MY3, 114-2119-M-033-001).
We thank Compal Electronics, Inc., for technical assistance with CGA.
\fi
Claude helped revise the text and check numbers and references; the authors verified all of it and take full responsibility.
\bibliographystyle{IEEEtran}
\bibliography{refs}

\end{document}